\documentclass[11pt, a4paper, copyright, gr]{google}

\usepackage[numbers, sort&compress]{natbib}
\usepackage{booktabs}
\usepackage{tikz}
\usepackage{xurl}
\usepackage[capitalize,noabbrev]{cleveref}

\uselogo{}
\renewcommand{\today}{}

\title{A Secure, End-to-End Encrypted Protocol for Item Tracking via BLE Beacons}


\author{Avinatan Hassidim}
\author{David Lazarov}
\author{Yossi Matias}
\author{Moti Yung}

\affil{Google Research}
\usetikzlibrary{arrows.meta}

\begin{abstract}
Crowdsourced Bluetooth Low Energy (BLE) beacon networks allow lost or stolen items to be located by leveraging nearby observer devices, such as smartphones and smart home appliances, to relay location reports through a cloud service. Operating such networks safely at scale requires protecting beacon owners as well as reporting observers against unauthorized tracking and ensuring that sensitive location telemetry remains confidential, even from the cloud service provider. We present here Eddystone-E2EE-EID, a cryptographic extension of Eddystone-EID which uses public-key mechanisms for arbitrary, unpaired observers to encrypt location reports end-to-end without trusting a central intermediary, while preventing persistent tracking of static identifiers via symmetric key rotation. During provisioning, the beacon and owner device establish a shared Ephemeral Identity Key (EIK), from which the beacon derives rotating elliptic curve public keys broadcast as compact Ephemeral Identifiers (EIDs). Discovering observers encrypt location reports using an ECIES-style hybrid scheme combining Elliptic Curve Diffie-Hellman (ECDH) key agreement and authenticated symmetric encryption, while the cloud service indexes only truncated EID hashes and ephemeral ciphertexts. Eddystone-E2EE-EID forms the foundation of Google’s Find Hub network protocol. This design guarantees end-to-end confidentiality, mutual anonymity between owners and observers, and strict cloud data minimization within a lightweight computational and storage budget of a few thousand arithmetic operations per rotation and a compact daily index footprint per beacon.
\end{abstract}

\begin{document}

\maketitle

\section{Introduction}
\label{sec:intro}

Beacons are typically small electronic devices operating under strict constraints of limited compute capabilities, lack of direct internet connectivity, and severe power budgets. In most deployments, they operate on a small coin-cell battery and communicate exclusively via Bluetooth Low Energy (BLE). These devices can be embedded in larger items, such as personal bags or luggage, or integrated as sub-systems in other electronic devices such as smartwatches or smartphones. For practical utility, they are required to achieve extreme power efficiency during continuous operation.

A foundational objective in BLE beacon architecture is leveraging their small physical footprint and extended operational lifespan to emit signals detectable by a ubiquitous network of more capable observer devices---such as smartphones, tablets, and smart home appliances. These observers process signals, perform location determination via GPS or network triangulation, and exchange data with cloud infrastructure.

With sufficient network coverage, this paradigm enables a resilient crowdsourced platform for locating lost or stolen items, while raising critical security and privacy challenges. In this report, we focus on protecting the data and privacy of legitimate beacon owners and discovering observers: ensuring via end-to-end encryption that location reports remain inaccessible to intermediate entities (including the cloud service provider), and rotating broadcast identifiers so third parties cannot track a beacon across observations. Mitigating unwanted tracking, in which a malicious actor plants a beacon to track another person without consent, relies on orthogonal system-level defenses and is outside the scope of this report.

The cryptographic primitives and architecture detailed in this report form the theoretical and implementation foundations for Google's Find Hub network protocol.

\subsection{Prior Work}
\label{sec:prior-work}

Google originally introduced the Eddystone open beacon format~\cite{google2015eddystone}, which specified beacon configuration mechanisms and standardized BLE advertisement payloads.
This initial specification primarily targeted static beacon deployments (e.g., location-aware retail or transit markers). Consequently, it did not address threats inherent to mobile beacon tracking, such as user profiling via static MAC addresses and immutable beacon identifiers. Such fixed identifiers render the beacon straightforward to track merely by scanning for known identifiers.

The Eddystone-EID specification~\cite{hassidim2016ephemeral} addressed these vulnerabilities by introducing rotating Ephemeral Identifiers (EIDs). During provisioning, the beacon and its owner share a secret key. The protocol generates a deterministic pseudo-random sequence of identifiers derived from this secret key and an internal beacon clock counter. Furthermore, cryptographic mechanisms for encrypting auxiliary telemetry data within the BLE payload were specified in~\cite{david2022eddystone}.

For crowdsourced item tracking, deployed systems such as Apple's Offline Finding network demonstrated the use of rotating elliptic-curve public keys with ECIES encryption by unpaired observers and hashed-key cloud indexing, as analyzed by Heinrich et al.~\cite{heinrich2021who}. Subsequent security analysis also showed that accepting reports for arbitrary broadcast public keys allows unauthenticated third parties to relay arbitrary data through the cloud infrastructure~\cite{braunlein2021sendmy}. Complementary cryptographic work on BLE beacons has further formalized real-time encrypted beacon-to-owner notifications via Extended Diffie-Hellman encryption (XDHIES)~\cite{david2025xdhies} and studied timing-based linkability under fixed-period identifier rotation, motivating randomized rotation scheduling~\cite{david2025battery}.

\subsection{Our Contribution}
\label{sec:contribution}

Leveraging beacon networks for privacy-preserving item tracking requires enabling any arbitrary finder (observer) to securely transmit encrypted location payloads to the beacon's owner. Because location data is highly sensitive, end-to-end encryption (E2EE) is mandatory to ensure payloads remain strictly unintelligible to intermediate entities, including the cloud service provider.
While Eddystone-EID effectively mitigates tracking of static identifiers via identifier rotation, it lacks built-in public-key infrastructure to support asymmetric payload encryption by arbitrary third-party observers. The identifiers are simply pseudo-random numbers, and since the observer of the beacon and the owner of the beacon never directly communicate, the only way to agree on a key is through a shared cloud service, which makes the encryption vulnerable to man-in-the-middle attacks.

We present Eddystone-E2EE-EID, an open cryptographic extension of Eddystone-EID tailored to large-scale, privacy-preserving item tracking. Beyond providing ECIES-style end-to-end confidentiality and mutual observer--owner anonymity, the design combines three practical properties: (i)~stateless, clock-masked AES-PRF scalar derivation from a single provisioned 256-bit symmetric key, preserving Eddystone-EID's lightweight setup; (ii)~encapsulation of compressed public-key $X$-coordinates directly within standard Eddystone Service Data frames rather than splitting key material across BLE MAC addresses~\cite{heinrich2021who}; and (iii)~owner pre-registration of active, truncated EID hashes on the cloud service, withholding raw EIDs from the server while rejecting reports for unregistered identifiers to mitigate relay abuse~\cite{braunlein2021sendmy}.

The remainder of this report is structured as follows: \cref{sec:requirements} outlines the security, operational, and privacy requirements. \cref{sec:protocol} presents the formal Eddystone-E2EE-EID protocol specification, including key derivation, BLE payload formulation, and encryption/decryption flows. \cref{sec:data-processing} describes the cloud processing model enforcing data minimization, and \cref{sec:performance} evaluates computational and storage efficiency.

\section{System Requirements and Threat Model}
\label{sec:requirements}

To establish a secure, privacy-preserving crowdsourced tracking network, the Eddystone-E2EE-EID protocol must satisfy specific operational, cryptographic, and security requirements:

\begin{itemize}[topsep=4pt, itemsep=4pt]
    \item \textbf{Identification:} The beacon must broadcast a BLE advertisement containing a dynamic ephemeral identifier (EID). This EID must allow the legitimate owner to identify the device without auxiliary communication, while remaining computationally indistinguishable from independently, uniformly sampled valid EIDs to non-owner observers. This makes sure that observers cannot link a beacon's current broadcast to its past broadcasts.
    \item \textbf{End-to-End Encryption:} The public broadcast parameter must enable any arbitrary, non-pre-negotiated observer device to encrypt location telemetry in a way only interpretable by the owner of the beacon.
    \item \textbf{Anonymity:} The protocol must provide mutually anonymous store-and-forward routing between beacon owners and discovering observers. Report payloads are relayed via a central cloud service without exchanging shared keys, network addresses, or client identity tokens: observers learn neither the beacon's persistent identity nor its owner, and owners learn nothing about the identity of reporting observers.
    \item \textbf{Data Minimization and Privacy:} The cloud service acts as an intermediate store, retaining only minimal, ephemeral hashed lookup keys and encrypted payloads. The cloud provider must be cryptographically incapable of decrypting location telemetry or forging valid reports for registered beacons from stored server state alone. It should also reject external report uploads targeting unregistered or unowned beacon identifiers.
    \item \textbf{Efficiency:} Given extreme energy constraints on beacon hardware, protocol operations must be highly efficient. Active BLE connections must be restricted exclusively to initial provisioning and rare key rotation events. Furthermore, the system architecture must scale effectively to support vast numbers of beacons and users.
\end{itemize}

\subsection{Threat Model and Authenticated Client Transport}
\label{sec:threat-model}

Because observer nodes submit reports without prior pairing with the beacon owner, malicious actors could construct arbitrary ciphertexts for observed EIDs and flood the cloud service with bogus location reports. To limit such abuse, transport-layer security, rate limiting, and client attestation are enforced independently at the client-to-server API boundary.

At the protocol layer, uploaded report packages carry no observer identifiers, ensuring observer anonymity with respect to the beacon owner. With respect to the cloud service itself, because the server resolves matched EID hashes to registered beacon entries and records ingestion timestamps (see \cref{sec:data-processing,sec:performance}), preventing the server from linking an uploading client to a specific beacon sighting---or correlating co-located sightings~\cite{heinrich2021who}---depends on orthogonal transport-layer protections (such as unlinkable attestation tokens, decoupling authentication from report storage, and network-level IP hiding) rather than on the Eddystone-E2EE-EID payload cryptography alone. A detailed analysis of this client-to-server transport and attestation architecture is outside the scope of this report.

\section{The Eddystone-E2EE-EID Protocol Architecture}
\label{sec:protocol}

\begin{figure}[t]
    \centering
    \resizebox{\textwidth}{!}{\begin{tikzpicture}[
    x=1cm, y=1cm,
    font=\small\sffamily,
    >=Latex,
    actor/.style={
        rectangle, rounded corners=5pt, line width=1pt,
        minimum width=4.35cm, minimum height=2.45cm,
        align=left, inner sep=7pt
    },
    beaconbox/.style={actor, draw=figBlue, fill=figBlueBg},
    ownerbox/.style={actor, draw=figPurple, fill=figPurpleBg},
    obsbox/.style={actor, draw=figGreen, fill=figGreenBg},
    cloudbox/.style={actor, draw=figOrange, fill=figOrangeBg},
    stepbadge/.style={
        circle, inner sep=1pt, minimum size=11.5pt,
        font=\scriptsize\sffamily\bfseries, text=white
    },
    flowarrow/.style={->, line width=1.05pt},
    biarrow/.style={<->, line width=1.05pt},
    dasharrow/.style={->, line width=0.95pt, dashed},
    edgelabel/.style={font=\scriptsize\sffamily, align=center, inner sep=2pt}
]

\definecolor{figBlue}{HTML}{1A73E8}
\definecolor{figBlueBg}{HTML}{E8F0FE}
\definecolor{figGreen}{HTML}{137333}
\definecolor{figGreenBg}{HTML}{E6F4EA}
\definecolor{figPurple}{HTML}{7627BB}
\definecolor{figPurpleBg}{HTML}{F3E8FD}
\definecolor{figOrange}{HTML}{C26401}
\definecolor{figOrangeBg}{HTML}{FEF7E0}
\definecolor{figGray}{HTML}{5F6368}

\node[beaconbox, anchor=south west] (beacon) at (0, 5.75) {%
    {\normalsize\bfseries\textcolor{figBlue}{BLE Beacon}}\\[3pt]
    {\scriptsize $\bullet$ Holds \textbf{EIK} \& clock $t$}\\[-1pt]
    {\scriptsize $\bullet$ $r = \mathrm{PRF}_{\mathrm{EIK}}(t) \bmod n,\; R = r \cdot G$}\\[-1pt]
    {\scriptsize $\bullet$ Broadcasts $\mathrm{EID} = X(R)$}%
};

\node[ownerbox, anchor=south west] (owner) at (12.25, 5.75) {%
    {\normalsize\bfseries\textcolor{figPurple}{Owner's Device}}\\[3pt]
    {\scriptsize $\bullet$ Holds \textbf{EIK} \& clock offset}\\[-1pt]
    {\scriptsize $\bullet$ Caches daily expected $\mathrm{EID}$s}\\[-1pt]
    {\scriptsize $\bullet$ Decrypts reports via $(\mathrm{EIK}, t)$}%
};

\node[obsbox, anchor=south west] (observer) at (0, 0.35) {%
    {\normalsize\bfseries\textcolor{figGreen}{Observer Device}}\\[3pt]
    {\scriptsize $\bullet$ Arbitrary node, \emph{no shared keys}}\\[-1pt]
    {\scriptsize $\bullet$ Ephemeral $(s,\, S = s \cdot G)$}\\[-1pt]
    {\scriptsize $\bullet$ $K = \mathrm{KDF}(X(s \cdot R))$, AES-EAX}%
};

\node[cloudbox, anchor=south west] (cloud) at (12.25, 0.35) {%
    {\normalsize\bfseries\textcolor{figOrange}{Cloud Service}}\\[3pt]
    {\scriptsize $\bullet$ Active $\mathrm{Hash}(\mathrm{EID})$ lookup table}\\[-1pt]
    {\scriptsize $\bullet$ Stores encrypted packages}\\[-1pt]
    {\scriptsize $\bullet$ \emph{No EIK, raw EID, or plaintext}}%
};

\draw[biarrow, draw=figPurple] ([yshift=0.58cm]beacon.east) -- ([yshift=0.58cm]owner.west)
    node[midway, above=3pt, edgelabel] {%
        \tikz[baseline=(b.base)]\node[stepbadge, fill=figPurple](b){1};\; \textbf{Provisioning \& Key Rotation (Sec. 3.1)}\\[1pt]
        Agree on \textbf{EIK} and synchronize beacon clock $t$%
    };

\draw[dasharrow, draw=figBlue] ([yshift=-0.48cm]beacon.east) -- ([yshift=-0.48cm]owner.west)
    node[midway, below=3pt, edgelabel, text=figGray] {%
        \textbf{Local Identification (Sec.~3.3):}\\[0.5pt]
        Nearby owner scans \& matches $\mathrm{EID}$ in local cache%
    };

\draw[flowarrow, draw=figBlue] ([xshift=-1.08cm]beacon.south) -- ([xshift=-1.15cm]observer.north)
    node[midway, right=6pt, edgelabel, align=left] {%
        \tikz[baseline=(b.base)]\node[stepbadge, fill=figBlue](b){3};\; \textbf{BLE Advertisement (Sec.~3.2)}\\[1.5pt]
        Broadcasts rotating $\mathrm{EID} = X(R)$\\[-0.5pt]
        {\color{figGray}(synced MAC rotation + jitter)}%
    };

\draw[flowarrow, draw=figGreen] ([yshift=0.18cm]observer.east) -- ([yshift=0.18cm]cloud.west)
    node[midway, above=3pt, edgelabel] {%
        \tikz[baseline=(b.base)]\node[stepbadge, fill=figGreen](b){4};\; \textbf{Anonymous E2EE Report Upload (Sec.~3.4)}%
    }
    node[midway, below=3pt, edgelabel] {%
        Payload: $\big\{\mathrm{Hash}(\mathrm{EID}),\; X(S),\; C,\; \mathrm{Tag}\big\}$\\[1pt]
        {\color{figGray}$C = \mathrm{AES\text{-}EAX}_K(\text{loc})$}%
    };

\draw[flowarrow, draw=figOrange] ([xshift=-1.08cm]owner.south) -- ([xshift=-1.15cm]cloud.north)
    node[midway, left=5pt, edgelabel, align=right] {%
        \tikz[baseline=(b.base)]\node[stepbadge, fill=figOrange](b){2};\; \textbf{Pre-register}\\[1.5pt]
        Backup, $\mathrm{Hash}(\mathrm{EID})$\\[-0.5pt]
        {\color{figGray}(Sec.~3.1, 4)}%
    };

\draw[flowarrow, draw=figPurple] ([xshift=0.08cm]cloud.north) -- ([xshift=0.15cm]owner.south)
    node[midway, right=5pt, edgelabel, align=left] {%
        \tikz[baseline=(b.base)]\node[stepbadge, fill=figPurple](b){5};\; \textbf{Fetch \&}\\
        \textbf{Decrypt}\\[1pt]
        {\color{figGray}via $(\mathrm{EIK}, t)$}\\
        {\color{figGray}(Sec.~3.5)}%
    };

\end{tikzpicture}}
    \caption{End-to-end architecture and protocol lifecycle of Eddystone-E2EE-EID across the beacon, owner client, arbitrary observer, and cloud service.}
    \label{fig:architecture}
\end{figure}
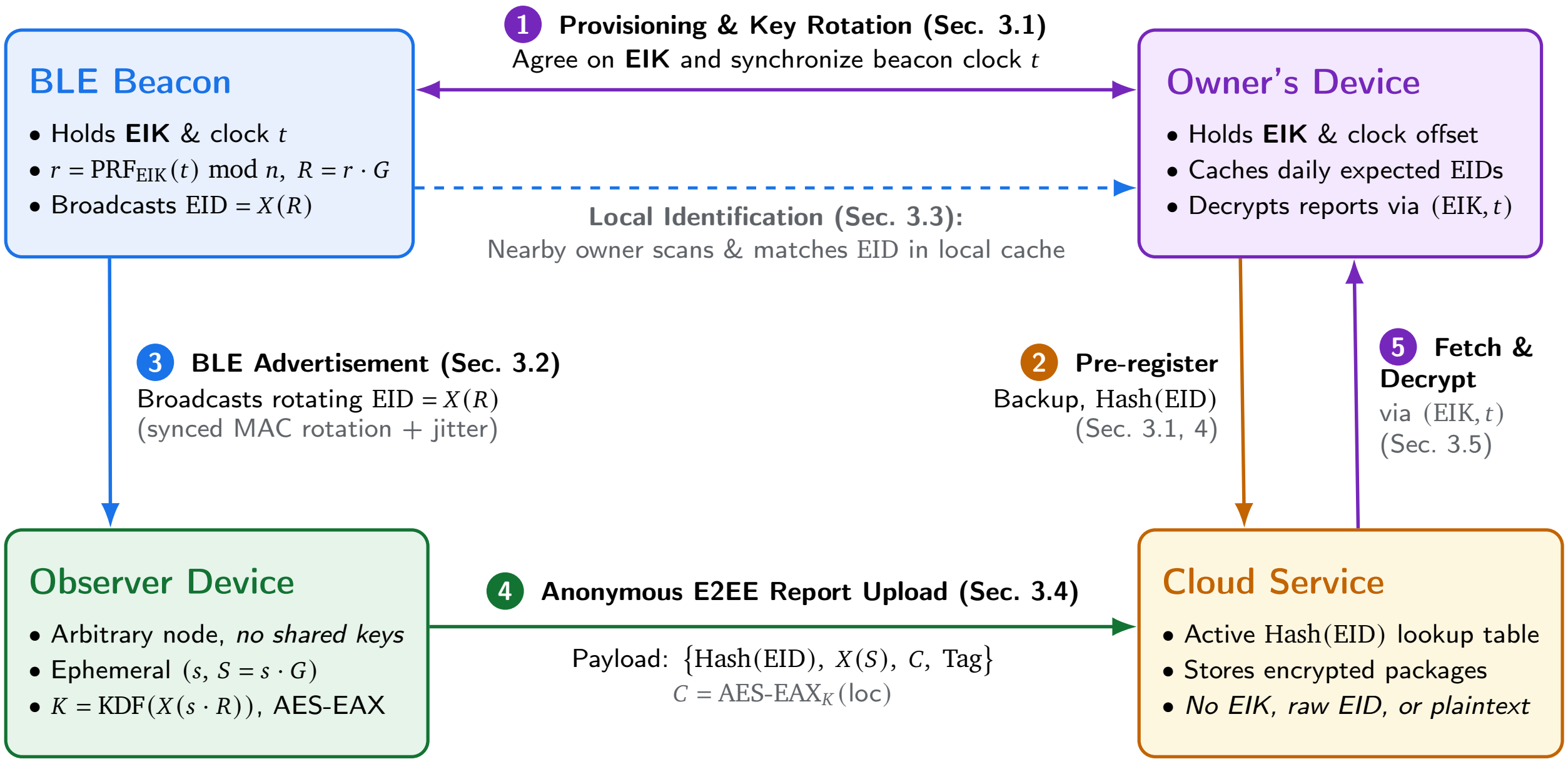

This section details the cryptographic workflow and formal operational stages of the Eddystone-E2EE-EID protocol~\cite{google2023findhub}.
An illustration is available in \cref{fig:architecture}.

\subsection{Provisioning and Configuration}
\label{sec:provisioning}

Prior to deployment, the beacon undergoes an initial provisioning phase with the owner's primary client device over a transient BLE connection (e.g., via Google Fast Pair).
The initial configuration is composed of the following phases:

\begin{enumerate}[topsep=4pt, itemsep=3pt]
    \item The beacon and the owner's phone agree on a shared key. The exact cryptographic details can vary based on the pairing mechanism being used, but essentially a key agreement protocol is used to derive a 256-bit symmetric key. We'll call that key the Ephemeral Identity Key (EIK).
    \item The beacon reports its current clock value to the owner's phone. Since a shared key was established, that communication---as well as any other data exchange between the beacon and its owner---can easily be encrypted.
    \item From that point on, the beacon advertises Eddystone-E2EE-EID BLE frames according to the specification described below.
    \item The owner's phone may back up the EIK on the cloud using mechanisms compatible with end-to-end encryption principles (such as biometric authentication or PIN codes with brute-force protection).
\end{enumerate}

While not strictly required, it is recommended to periodically rotate the EIK. This is intended to protect against any potential leak of the EIK, such as physical extraction from the beacon or the phone. If supported, the phone is expected to automatically perform the following sequence every period defined by the system:

\begin{enumerate}[topsep=4pt, itemsep=3pt]
    \item Detect the beacon based on its Eddystone advertisement.
    \item Establish a BLE connection to it.
    \item Set a completely new and random EIK, while proving knowledge of the previous value.
    \item Synchronize this new key with the cloud service, e.g., by retrieving and re-encrypting any end-to-end encrypted data using the new key.
\end{enumerate}

\subsection{BLE Advertisements}
\label{sec:advertisements}

The BLE advertisement payload utilizes standard Eddystone Service Data structures. The payload contains a dynamic Ephemeral Identifier (EID) derived via elliptic curve public key construction as detailed in this section. The public key is the main content of the BLE advertisement, and thus we need to minimize its size: advertising larger BLE frames requires more power, and the frame size is very limited in older versions of the BLE specification. Elliptic curve cryptography thus makes a good fit, as it provides the same level of security compared to other methods, while using smaller key sizes.

It is worth noting that similar to other protocols, the EID rotates over time, and we need to trade off compute efficiency and performance against privacy. While theoretically we could rotate the identifier every second, in practice beacons only rotate their identifier every few minutes.

The reasoning behind this practice is the EID resolution process. When a phone tries to identify an owned beacon, for example, the way to do that is to perform a BLE scan and match the scanned EID against a list of expected values. This means that it must calculate all potential EID values and account for any potential delay between the BLE advertisement and the processing. That can easily accumulate to minutes if processing is batched for power efficiency on the phone's side. Frequent rotations mean more potential EID values to match against, which require more caching storage and compute both from the owner's phone and from the server (in our suggested approach).

To prevent cross-layer identity linking~\cite{david2022eddystone, heinrich2021who} and timing-based correlation across periodic rotations~\cite{david2025battery}, the beacon must synchronize the rotation of its randomized MAC address alongside the EID while applying uniform jitter to the rotation timing.

In Eddystone-E2EE-EID, the ephemeral identifier is calculated as follows:

\begin{enumerate}[topsep=4pt, itemsep=3pt]
    \item We first define a PRF to generate random values. Similar to Eddystone-EID~\cite{hassidim2016ephemeral}, this can be done by AES-ECB-256 encrypting two domain-separated 128-bit plaintext blocks with distinct per-block salt values along with the beacon's current clock value (masked per the rotation period), with the EIK.
    \item We assume a predefined standard elliptic curve, which includes a finite field $\mathbb{F}_p$, a curve equation, a base point $G$, and order $n$.
    \item The result of the computation from step~1, modulo $n$, is used as the secret exponent denoted $r$.
    \item We calculate a point $R = r \cdot G$ on the curve. That point is used as the public key in our protocol.
    \item To minimize the size of the EID, we define it to be the $X$ coordinate of the calculated point of the curve. As we'll see in the next sections, this is sufficient for performing encryption and decryption correctly.
\end{enumerate}

\subsection{Local Identification by the Owner}
\label{sec:local-id}

Similar to how the beacon calculates its advertisements, the owner's phone has the needed information to calculate the potential EID values as well: it knows the EIK, the beacon's clock value, and its offset from the real clock. The phone can pre-calculate the values once a day and cache them. Identification is then a trivial lookup in the set of these values.

The owner's phone may also persist the location of the beacon on the cloud service, e.g., for retrieval on a secondary phone or desktop. In that case end-to-end encryption is trivially achievable using the EIK.

\subsection{Encryption}
\label{sec:encryption}

Upon observing an Eddystone-E2EE-EID broadcast, an arbitrary observer node encrypts location payloads via the following ECIES-style hybrid scheme:

\begin{enumerate}[topsep=4pt, itemsep=3pt]
    \item The observer uses the received EID as the $X$ coordinate to reconstruct the public key point $R$ on the predefined elliptic curve by substitution in the curve's equation, after verifying that the value of $X$ is within the expected range. Since there are two potential $Y$ values, it picks one of them (e.g., always the positive option). By leveraging Elliptic Curve Cryptography within this scheme, smaller public key sizes are achieved without compromising underlying security guarantees.
    \item The observer generates a new ephemeral key pair $(s, S)$, where $s$ is a randomly generated secret exponent in $\mathbb{Z}_n - \{0\}$ and $S = s \cdot G$ is the corresponding public key point on the curve.
    \item A symmetric key $K$ is derived by applying a Key Derivation Function (KDF) to the $X$ coordinate of the point $s \cdot R$.
    \item The message is encrypted with symmetric encryption, using $K$ as the secret key. We recommend using AES with EAX mode, using a partial combination of the lower bits of $X(R)$ and $X(S)$ as a nonce, so that the receiver can authenticate the content of the message.
    \item The encrypted location, the $X$ coordinate of $S$, a hashed representation of the EID (used by the receiver to retrieve the full EID value), and the authentication tag (if AES-EAX was used) are uploaded to the cloud service.
\end{enumerate}

This forms a hybrid encryption mechanism, which allows using Elliptic Curve Diffie-Hellman (ECDH) to derive a symmetric key and then use it to efficiently encrypt an arbitrary-length message. Using AES-EAX we also include an authentication mechanism which prevents someone from altering the content of the message, unless they know the full representation of the EID.

\subsection{Decryption}
\label{sec:decryption}

Upon querying encrypted report records from the cloud, the owner client decrypts payloads via the following sequence:

\begin{enumerate}[topsep=4pt, itemsep=3pt]
    \item The hashed representation of the EID included by the sender is used to match against the possible EID values within the relevant time window and reconstruct its full representation.
    \item That EID value corresponds with a certain beacon clock value. That value, along with the EIK, is used to calculate the secret exponent $r$.
    \item The owner reconstructs $R$ and $S$ by substituting the EID and the $X$ coordinate of $S$ in the curve's equation. We use the same strategy for picking the $Y$ coordinate (e.g., use the positive option).
    \item A symmetric key $K$ is derived by applying a KDF to the $X$ coordinate of the point $r \cdot S$.
    \item Use $K$ to decrypt the message. If AES-EAX was used, the nonce can be reconstructed using the same strategy used during encryption.
\end{enumerate}

\section{Data Processing}
\label{sec:data-processing}

We suggest an approach for processing the uploaded data in the cloud service in a way compliant with the requirements described earlier.

As explained in the previous section, the owner's phone should periodically compute EID values and cache them locally, to allow an efficient identification of owned beacons. While doing so, the phone can upload a hashed version of the EIDs to the cloud service.

The cloud service maintains a large lookup table of hashed EIDs, which allows it to quickly identify a beacon given an EID associated with it (or an EID hashed in the same way).

Periodically, the service deletes EIDs which are associated with time windows in the past. It won't need them, as the lookup table is only used for resolving reports, and those are not expected to be received after a very long time---and if so, they're probably not very interesting.

When processing ingested reports from observer nodes, the cloud executes the following workflow:

\begin{enumerate}[topsep=4pt, itemsep=3pt]
    \item It matches the hashed EID included in the uploaded data against the known values. If not found, the report is dropped.
    \item If found, it resolves the hashed value into a stable identifier representing a beacon that was previously registered in the system by its owner.
    \item The service persists the new report while deleting older reports if such exist.
\end{enumerate}

Because the cloud service lacks raw EID values or EIKs, it remains cryptographically incapable of decrypting payloads or performing blind remote ciphertext forgery.
By restricting report ingestion strictly to registered active hash entries, the cloud service prevents arbitrary data transmission~\cite{braunlein2021sendmy}.
It also allows it to follow the data minimization requirement: since EIDs are associated with a specific beacon, and since we're typically only interested in the most recent information available, older information can be deleted.

\section{Performance and Computational Overhead}
\label{sec:performance}

This section evaluates computational complexity, memory requirements, and bandwidth footprints across network participants.

\paragraph{Beacon Computations.} On every rotation interval (e.g., 1024 seconds), the beacon performs a single AES-ECB-256 encryption using the shared Ephemeral Identity Key (EIK) to derive a pseudo-random scalar exponent. It then performs one scalar multiplication on the elliptic curve to compute the public point $R$, deriving the EID from its $X$ coordinate. These translate to a few thousand arithmetic operations, performed roughly 80 times a day. This is trivial even for a less capable device such as a beacon.

\paragraph{Phone Computations.} To pre-generate expected EIDs for a full day assuming a 1024-second rotation interval, the phone must generate roughly 80 values. This is very similar to the beacon's side, only that the phone computes all values at once. Before uploading the values to the service the EIDs are hashed, which is also a trivial operation. Overall, also for the phone's side the expected pre-computations sum up to a few hundred thousand of arithmetic operations per day.

Local identification is a simple lookup in a container, with a few hundred elements per beacon (accounting for multi-day look-ahead and clock-drift tolerance windows).

Encryption and decryption both rely on well-known cryptographic primitives such as ECDH, KDF, and AES---all can be done efficiently on a modern phone.

\paragraph{Cloud Infrastructure Capacity.} It is sufficient for the server to store an 80-bit representation of the hashed EID, along with the validity timestamp. The chance of collision within a specific time window is very small: if the system scales to 1 billion beacons and we use a 3-day sliding window for EID resolution, we can expect less than 10 collisions per year. Multiplied by ${\sim}80$ EIDs per day and including overheads, the server needs to store about 2~KB of data per beacon, per day. This is also the amount of data being uploaded daily by the phone, not including the location reports themselves, which can vary by implementation and other factors.

The cloud service also stores uploaded location packages for registered beacons. Each encrypted package consists of the hashed EID (10 bytes), the observer's ephemeral public key (up to 32 bytes), an authentication tag (16 bytes), the encrypted payload (typically a few hundred bytes), and associated metadata such as a timestamp (8 bytes). This results in a total payload size of less than 1~KB per report. By enforcing data minimization policies (e.g., storing a limited number of location reports per beacon and removing expired entries), storage demands per active beacon remain in the order of a few kilobytes.

\section{Conclusion}
\label{sec:conclusion}

In this technical report, we presented Eddystone-E2EE-EID, an evolution of the Eddystone beacon protocol designed to enable secure, privacy-preserving location tracking. By integrating rotating ephemeral identifiers with end-to-end encryption based on elliptic curve cryptography, the system allows arbitrary observers to report beacon locations without exposing the user's identity or the plaintext location to intermediate services. The protocol satisfies critical requirements including mutual anonymity between owners and observers, minimal communication, and strict data minimization for cloud infrastructure. Furthermore, key rotation and secure key backup mechanisms protect against physical extraction and key compromise over time. Together, these design principles establish a robust privacy and security foundation for large-scale item-finding networks.

\section*{Acknowledgments}
We thank Omer Berkman and Liron David for their valuable discussions and research contributions to this project.

\bibliography{references}

@misc{google2015eddystone,
  author       = {{Google}},
  title        = {{Eddystone}},
  year         = {2015},
  howpublished = {\url{https://github.com/google/eddystone}}
}

@techreport{hassidim2016ephemeral,
  author      = {Hassidim, Avinatan and Matias, Yossi and Yung, Moti and Ziv, Alon},
  title       = {{Ephemeral Identifiers: Mitigating Tracking \& Spoofing Threats to BLE Beacons}},
  institution = {Google},
  year        = {2016}
}

@article{david2022eddystone,
  author  = {David, Liron and Hassidim, Avinatan and Matias, Yossi and Yung, Moti and Ziv, Alon},
  title   = {{Eddystone-EID: Secure and Private Infrastructural Protocol for BLE Beacons}},
  journal = {IEEE Transactions on Information Forensics and Security},
  volume  = {17},
  pages   = {3877--3889},
  year    = {2022},
  doi     = {10.1109/TIFS.2022.3214074}
}

@misc{google2023findhub,
  author       = {{Google}},
  title        = {{Find Hub Network Accessory Specification}},
  year         = {2023},
  howpublished = {\url{https://developers.google.com/nearby/fast-pair/specifications/extensions/fmdn}}
}

@article{heinrich2021who,
  author  = {Heinrich, Alexander and Stute, Milan and Kornhuber, Tim and Hollick, Matthias},
  title   = {{Who Can Find My Devices? Security and Privacy of Apple's Crowd-Sourced Bluetooth Location Tracking System}},
  journal = {Proceedings on Privacy Enhancing Technologies},
  volume  = {2021},
  number  = {3},
  pages   = {227--245},
  year    = {2021},
  doi     = {10.2478/popets-2021-0045}
}

@misc{braunlein2021sendmy,
  author       = {Br{\"a}unlein, Fabian},
  title        = {{Send My: Arbitrary Data Transmission via Apple's Find My Network}},
  year         = {2021},
  howpublished = {Positive Security Blog, \url{https://positive.security/blog/send-my}}
}

@inproceedings{david2025xdhies,
  author    = {David, Liron and Berkman, Omer and Hassidim, Avinatan and Lazarov, David and Matias, Yossi and Yung, Moti},
  title     = {{Extended Diffie-Hellman Encryption for Secure and Efficient Real-Time Beacon Notifications}},
  booktitle = {2025 IEEE Symposium on Security and Privacy (SP)},
  pages     = {4406--4418},
  year      = {2025},
  doi       = {10.1109/SP61157.2025.00230}
}

@article{david2025battery,
  author  = {David, Liron and Hassidim, Avinatan and Matias, Yossi and Yung, Moti},
  title   = {{The Battery Insertion Attack: Is Periodic Pseudo-randomization Sufficient for Beacon Privacy?}},
  journal = {Proceedings on Privacy Enhancing Technologies},
  volume  = {2025},
  number  = {1},
  pages   = {707--719},
  year    = {2025},
  doi     = {10.56553/popets-2025-0037}
}

\end{document}